%% file: IEEE-conference-template-062824.tex
\documentclass[conference]{IEEEtran}
\IEEEoverridecommandlockouts

\usepackage{cite}
\usepackage{amsmath,amssymb,amsfonts}
\usepackage{graphicx}
\usepackage{textcomp}
\usepackage{xcolor}
\usepackage{booktabs}
\usepackage{colortbl}
\usepackage{multirow}
\usepackage{pgfplots}
\usepackage{comment}
\pgfplotsset{compat=1.16}
\usepgfplotslibrary{groupplots}
\usetikzlibrary{positioning,fit,arrows.meta,backgrounds,shapes.geometric,calc}
\usepackage[hidelinks]{hyperref}

\newcommand{\pending}[1]{\textcolor{red}{\textbf{#1}}}
\newcommand{\gentable}[1]{\IfFileExists{tables/#1.tex}{\resizebox{\columnwidth}{!}{\input{tables/#1.tex}}}{\pending{(no measured data yet)}}}

\newcommand{\genplot}[1]{\IfFileExists{tables/#1.tex}{\input{tables/#1.tex}}{\pending{(no measured data yet)}}}

\begin{document}
\bstctlcite{IEEEexample:BSTcontrol}

\title{PQC Migration: End-to-End Performance Profiling of Quantum Cryptographic Algorithms in QUIC}
	\author{
       \IEEEauthorblockN{Rahul, Manjesh K. Hanawal}
        \IEEEauthorblockA{
        IIT Bombay, India}
        
        \and

        \IEEEauthorblockN{Sameer G. Kulkarni}
        \IEEEauthorblockA{
        IIT Gandhinagar, India}

        \and
   
        \IEEEauthorblockN{K Tirumaleswar Reddy}
        \IEEEauthorblockA{
        Nokia, India}
    }

\maketitle

\begin{abstract}
Post-quantum signatures make the TLS 1.3 handshake several times larger, and QUIC limits what a server may send to an unvalidated client to three times the bytes it has received.
We measure how this limit interacts with the ClientHello and with the certificate.
We implement in \texttt{aioquic}, on the final FIPS~203 and FIPS~204 algorithms, three ClientHello key-share strategies, the four certificate-size reductions named in the IETF guidance for post-quantum TLS (cached information, compression, abridged certificates and Trust Anchor IDs), and landmark-relative and standalone Merkle Tree Certificates with an issuance log, two cosigners and trust anchor negotiation.
Over 672 configurations, four emulated networks and 1.19 million verified handshakes, the round-trip count follows from flight size against budget in every cell, and the key share sets the budget.
A three-certificate ML-DSA-44 chain takes two round trips (126~ms on LTE against 65~ms for ECDSA); abridging and Trust Anchor IDs halve the flight but still overflow.
A landmark-relative Merkle Tree Certificate restores one round trip (65~ms), but only behind a post-quantum ClientHello, whose second datagram doubles the budget; after an X25519 ClientHello the same certificate stalls.
A standalone Merkle Tree Certificate stalls even with an ECDSA key, and HelloRetryRequest adds a round trip in our measurement without ever saving one.
\end{abstract}


\section{Introduction}
A cryptographically relevant quantum computer (CRQC) would break the key exchange and the signatures of every TLS 1.3 handshake \cite{rfc9958, rfc8446}.
Recorded traffic may be decrypted at a later time, so key exchange is being updated first, and hybrid ML-KEM key exchange is already widely deployed.
Post-quantum authentication follows more slowly, and its certificates are far larger: in our testbed a three-certificate ECDSA P-256 chain occupies 1520 bytes of the TLS Certificate message, the same chain with ML-DSA-44 \cite{fips204} 12\,307 bytes.

Over TCP, a larger handshake costs more segments.
Over QUIC \cite{rfc9000} it can cost a round trip: until the server has validated the client's address, it may send at most three times the bytes received from it.
A client Initial datagram carries at least 1200 bytes; therefore, a server answering one datagram may send 3600 bytes and must wait for the client before sending more.

The IETF guidance on post-quantum TLS applications \cite{uta-pqc-app} names key-share strategies and certificate-size reductions but does not discuss this limit, and Merkle Tree Certificates \cite{mtc}, which replace the CA signatures of a chain with a proof that the certificate was logged, have been implemented for TLS \cite{digicert-mtc, pohl2025} and tested in Chrome \cite{cf-mtc, mtc-early}, but we know of no measurement against QUIC's limit.
We implemented these mechanisms in one QUIC stack and measured them against the limit.
Our main observation is that key exchange and authentication are coupled through the budget: the post-quantum key share makes the ClientHello span two datagrams, which doubles what the server may send, and decides whether a post-quantum certificate fits.

Our contributions are:
\begin{enumerate}
\item Implementations in \texttt{aioquic} of three ClientHello strategies, cached information, compression, abridged certificates, Trust Anchor IDs, and Merkle Tree Certificates with an issuance log sized like a public CA, two cosigners and trust anchor negotiation, configured after Chrome's draft policy \cite{cqrp}.
\item A full-factorial measurement of four key-exchange groups, three strategies, two signature schemes and seven certificate settings on four network profiles, with sizes, budgets and stalls taken from packet captures, and a sensitivity analysis of client datagram size, chain depth, ML-DSA-65, Signed Certificate Timestamps (SCTs) and cosigner count built on the validated budget model.
\item Guidance on which combinations keep a post-quantum handshake at one round trip.
\end{enumerate}

\section{Background and Related Work}
\subsection{The amplification budget}
QUIC carries the TLS handshake in CRYPTO frames inside Initial and Handshake packets \cite{rfc9001}.
The server counts its bytes against three times the bytes received until the address is validated, normally by the client's first Handshake packet.
Whether the server can send its flight at once therefore depends on two quantities: the flight, dominated by the certificate, and the bytes the client has sent.
An ML-KEM-768 encapsulation key alone is 1184 bytes \cite{fips203}, so a ClientHello carrying it spans two Initial datagrams and raises the budget to 7200 bytes.
After a HelloRetryRequest the server has received both ClientHellos, three datagrams, but its HelloRetryRequest datagram, padded to 1200 bytes, has already used part of the budget, which leaves 9600 bytes.
A client may also send larger Initial datagrams or pad its ClientHello across more of them, at the cost of upstream bytes.

\subsection{Mechanisms under test}
For key exchange the guidance recommends hybrid groups such as X25519MLKEM768 and SecP384r1MLKEM1024 \cite{rfc10024}.
A client that does not know which group the server wants can send a traditional and a hybrid share at once, send only the traditional share and accept a HelloRetryRequest, or read the server's preference from an HTTPS DNS record \cite{rfc9460, key-share-prediction}.
For certificate size it names cached information \cite{rfc7924}, compression \cite{rfc8879}, abridged certificates \cite{cert-abridge} and Trust Anchor IDs \cite{trust-anchor-ids}; the last two remove CA certificates, while compression gains little on near-random keys and signatures.

A Merkle Tree Certificate CA appends each certificate to a log hashed as in Certificate Transparency \cite{rfc9162} and signs subtree heads instead of individual certificates \cite{mtc}.
The certificate carries an inclusion proof to such a subtree.
A \emph{standalone} certificate (MTC-S) also carries signatures on the subtree, from the CA and from cosigners that mirror the log; Chrome's draft policy asks for the CA and at least one independent mirror \cite{cqrp}.
A \emph{landmark-relative} certificate (MTC-L) ends its proof at a landmark, a subtree that relying parties receive ahead of time, and carries no signature.
Landmarks are allocated hourly and certificates live seven days, so a relying party keeps 169 landmarks in the draft (Chrome's policy allows up to 220).
Trust Anchor IDs tell the server which landmarks and logs the client trusts, and a client with stale landmarks receives the standalone form.

\subsection{Related work}
Benchmarks of post-quantum TLS 1.3 over TCP find that message size and link conditions move handshake time more than the arithmetic \cite{paquin2020, sikeridis2020, sikeridis-conext, sosnowski2023, kampanakis2024, alnahawi2024}.
QUIC studies add post-quantum key exchange and authentication and rank algorithms \cite{kempf2024, raavi2022, montenegro2026}; none varies the ClientHello strategy or the certificate-size mechanisms.
Nawrocki et al.\ show that classical certificates can force extra round trips in QUIC \cite{nawrocki2022}, and related work studies acknowledgment timing and post-quantum time to first byte \cite{muecke2024, chou2026}.
To shrink authentication, earlier work omits or suppresses intermediate certificates \cite{kampanakis2022, sikeridis2022} or replaces handshake signatures with key encapsulation \cite{kemtls}.
Merkle Tree Certificates have been implemented in TLS \cite{pohl2025}, and in a Chrome and Cloudflare experiment on real traffic landmark-relative certificates with classical signatures were about 9\% faster at the median, with 0.5 to 1.5\% of clients holding stale landmarks \cite{cf-mtc, mtc-early}.
Other work compares QUIC with TCP on impaired paths \cite{shreedhar2022, wolsing2019}.
To our knowledge, no earlier study measures ClientHello strategies, the guidance's size reductions and Merkle Tree Certificates together on QUIC with budgets taken from packet captures.

\section{Testbed}
\begin{figure*}[t]
\centering
\input{fig_testbed.tex}
\caption{Testbed, from launch to result. The experiment controller starts a fresh client and server container pair for every run of a cell. Both containers run our patched QUIC/TLS stack, and each impairs its own egress traffic with netem. Packet captures on the server, and timers and counters on the client, feed the result store.}
\label{fig:testbed}
\end{figure*}
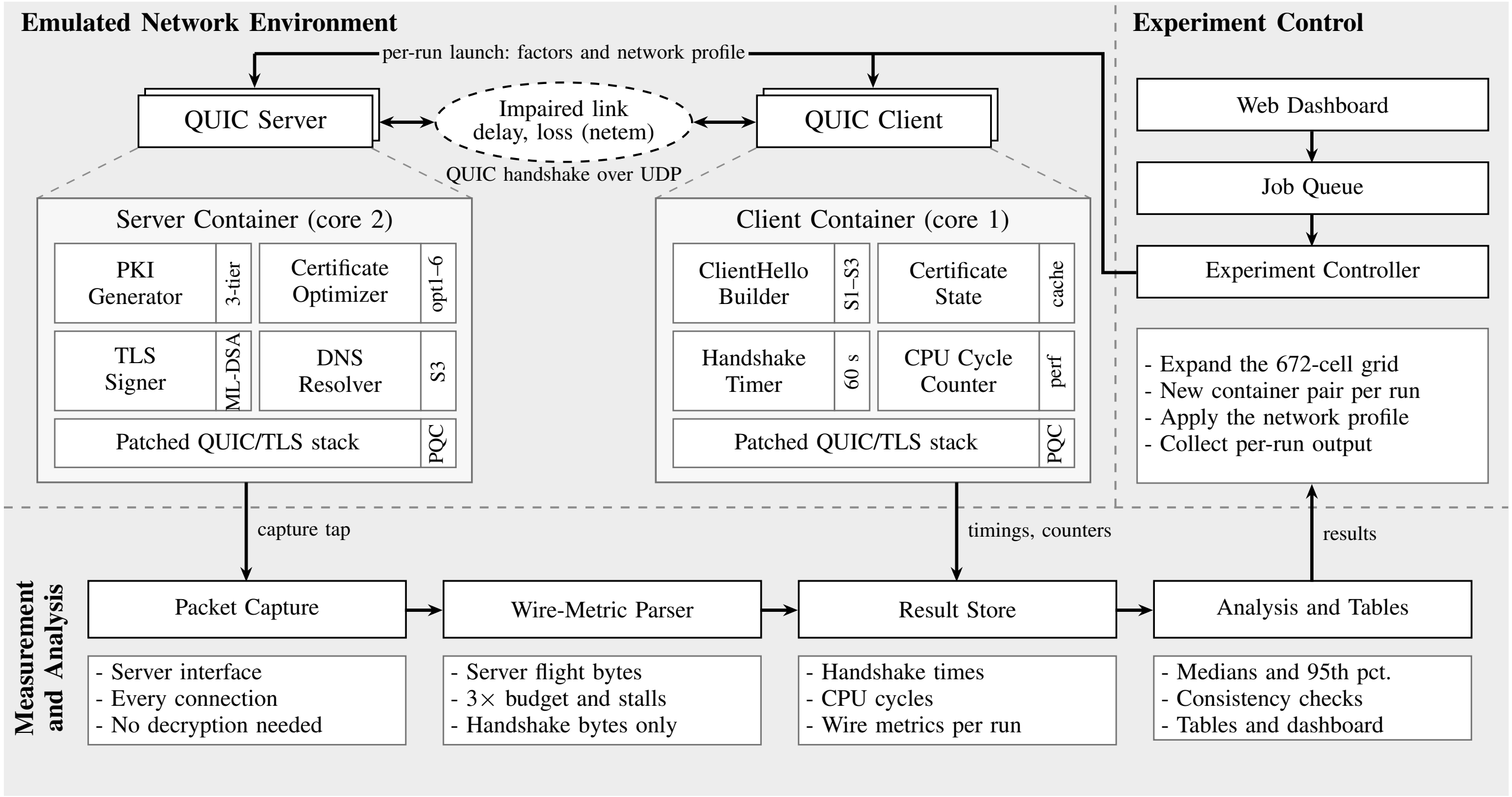

Fig.~\ref{fig:testbed} shows the testbed; its code, the data of every run and the instructions to reproduce them are available online \cite{artifact}.
A dashboard queues launches; \texttt{experiment.py} expands each launch into cells and for every run starts a client and a server container from one image on a Docker bridge, each pinned to its own core of an Intel Core i7-14700K (Linux 6.17, \emph{performance} governor, turbo off).

\subsection{What we implemented}
No QUIC library supports most of these drafts, so we changed the TLS layer of \texttt{aioquic} \cite{aioquic}.
All cryptography uses FIPS~203 and FIPS~204 from \texttt{pyca/cryptography} 50.0.2 with OpenSSL 4.0.3 \cite{pyca}; hybrid shares follow the hybrid specification \cite{rfc10024}.
Our issuer, on the same library, creates the X.509 PKI and the Merkle Tree Certificates for one leaf key.
The server signs CertificateVerify with the real key, and the client validates the chain inside the TLS library with the library's Web PKI path validator, so a configuration that cannot authenticate fails instead of producing a timing.
We raised the \texttt{aioquic} CRYPTO buffer from 16 to 256~kB, which silently truncated post-quantum flights.
Cached information and compression follow their RFCs.
Merkle Tree Certificates follow the wire format of draft -01 \cite{mtc}, and Trust Anchor IDs use the \texttt{trust\_anchors} code point 0xCA34 of BoringSSL.
Abridged certificates and the DNS hint are our own prototypes of each draft's idea, whose framing can differ from a final standard by a few bytes.

\subsection{Merkle Tree Certificate issuance}
Proof length depends on the certificate's position in the log, so we size the log for a CA issuing 4.4 million entries per hour, the rate of the draft's size estimates, and fill it with entries in the real log-entry format up to our leaf at index $4.4\times10^9$.
Landmarks fall on hour boundaries and checkpoints every 2~s; the proof to the landmark has 23 hashes (736 bytes) and the proof to the checkpoint that the standalone certificate is signed over has 11.
After Chrome's draft policy \cite{cqrp}, the leaf carries only the server-authentication usage and a seven-day validity, and the checkpoint is cosigned with ML-DSA-44 by the CA and an independent mirror; unlike that policy, our leaf keeps a 50-byte subject name.
The client trusts the log, both cosigners and the last seven days of landmarks, and requires the mirror signature.
With an ML-DSA-44 key, MTC-L is 2367 bytes and MTC-S 6837 bytes, against 12\,307 bytes for the X.509 chain; with ECDSA they are 1124 and 5594 bytes, against 1520.

\subsection{Amplification limit and address validation}
Stock \texttt{aioquic} enforces the limit: until validation, the server may emit three times the bytes received, minus the bytes already sent, and every received datagram counts, including the padded Initial acknowledgments a client sends.
It validates the address on the first client Handshake packet, which only a client holding the server's Initial keys can produce.
We use neither Retry nor address tokens, so every connection starts unvalidated, as a first contact does.
A validated server would then be held by its 12~kB initial congestion window instead.

\subsection{Certificate settings}
The X.509 PKI has a root, two intermediate CAs and a leaf, so the server sends three certificates; most Web PKI servers send two, and Section~\ref{sec:sens} covers that case.
\emph{Full chain} sends them unchanged.
\emph{Cached information} \cite{rfc7924}: the client stores the Certificate message of a warm-up handshake and sends its SHA-256 fingerprint, which the server echoes in place of the certificates; this applies to a returning client that holds no resumption ticket, since with a ticket no certificate is sent at all.
\emph{Compression} \cite{rfc8879}: Brotli or zlib, computed once.
\emph{Abridged} \cite{cert-abridge}: client and server share a list of CA certificates and a Zstandard \cite{rfc8878} dictionary built from them; the server replaces each listed CA certificate by an index and compresses the rest.
For the last three settings the server holds four paths for the same key, each tagged with the trust anchor it chains to, lists their identifiers in EncryptedExtensions, and sends the three-certificate chain when the client names none.
\emph{TAI} \cite{trust-anchor-ids}: the client names a second root and receives a one-certificate path, as it would with a preloaded intermediate.
\emph{MTC-L}: the client names its newest landmark and the log, and verifies the proof against its landmark hash.
\emph{MTC-S}: the client names only the log, as one with stale landmarks would, and verifies the CA and mirror signatures.

\subsection{ClientHello strategies}
Our server prefers the post-quantum group.
\emph{S1} attaches the classical and the post-quantum share (X25519 with ML-KEM-768 or X25519MLKEM768, P-384 with SecP384r1MLKEM1024).
\emph{S2} attaches only the classical share; the server answers with a HelloRetryRequest and the client sends a second ClientHello.
\emph{S3} first queries a resolver for the server's HTTPS record \cite{rfc9460} and attaches only the share it names \cite{key-share-prediction}; the lookup is timed separately.
With X25519 the three strategies send the same ClientHello.

\subsection{Experiment design and network profiles}
Every combination of four key-exchange groups, three strategies, two signature schemes (ECDSA P-256 and ML-DSA-44), seven certificate settings and four network profiles is run, 672 cells, each ten times for 60~s after three warm-up handshakes; each key-exchange group ran as one campaign on a separate day.
DC has no added delay or loss (bridge RTT below 0.1~ms); 5G is a campus deployment with a 10~ms RTT and 1\% loss; MGD a managed link with a 30~ms RTT and no loss; LTE a mobile network with a 60~ms RTT and 2\% loss.
Both containers apply half the RTT, with 10\% normal jitter, and the loss rate to their own egress traffic, so loss applies per direction.
\texttt{aioquic} starts with a 100~ms RTT estimate, which sets the cost of a lost first flight to about 200~ms.
The S3 resolver runs in the server container behind the same path, with a 2~s timeout and no retry, so its lookup cost is an upper bound for a client with a nearby resolver.

\subsection{Metrics}
\label{sec:metrics}
The server captures its interface with \texttt{tshark}.
\emph{Server flight} is the bytes of the server's Initial and Handshake datagrams in one handshake, without post-handshake data.
The \emph{budget} is three times the client bytes received before the server's first Handshake packet, minus the server bytes already sent.
A \emph{stall} is recorded when the server pauses at 95\% or more of the budget with handshake data still to send.
\emph{Handshake time} runs on the client from opening the connection to handshake completion; a cell reports the median over its ten per-run medians, and round trips are counted from these times.
Tail statistics pool the about 900 recorded handshakes of a cell, with nearest-rank percentiles and the spread over runs.
The client verified the intended certification path in every run and counts its process CPU cycles with \texttt{perf\_event\_open}.

\begin{table*}[t]
\centering
\caption{Does the key-exchange group change the round-trip count? Median handshake time (ms) with the full three-certificate chain; the small number and shading give the round trips (green one, orange two, red three), the same on every network. With S1 the groups differ by at most 2~ms per network; the signature and the strategy set the round trips, and X25519 needs no retry with S2.}
\label{tab:main}
\footnotesize
\IfFileExists{tables/tab_main.tex}{\input{tables/tab_main.tex}}{\pending{(no data)}}
\end{table*}

\section{Results}
\label{sec:results}
No handshake failed or timed out in any of the 6720 runs.

\begin{figure}[t]
\centering
\IfFileExists{tables/fig_flight.tex}{\input{tables/fig_flight.tex}}{\pending{(no data)}}
\caption{Why ML-DSA-44 handshakes take an extra round trip. Server flight per certificate setting with the hybrid ClientHello and S1 (median of ten runs), split at its 7.2~kB budget (dashed); blue bytes leave at once, red bytes wait one round trip. The dotted line is the 3.6~kB budget of an X25519 ClientHello. Only cached information and MTC-L fit with ML-DSA-44.}
\label{fig:stall}
\end{figure}
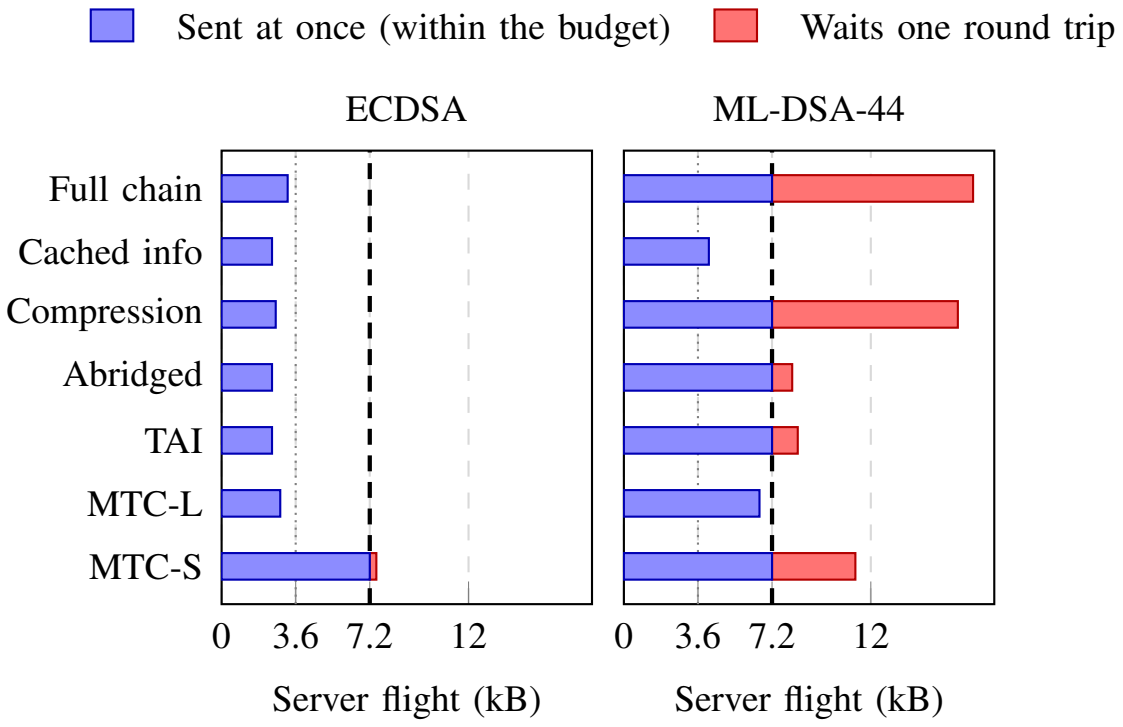

\subsection{Where the extra round trip comes from}
Fig.~\ref{fig:stall} splits each server flight at the budget.
Comparing flight with budget predicts the stall flag of all 672 cells, so the round trips below follow from bytes.
ECDSA flights with an X.509 path are 2.4 to 3.2~kB and fit.
The ML-DSA-44 full chain is 17.0~kB; compression removes 4\% of it.
Abridged certificates and TAI remove the CA certificates and halve the flight to 8.2 and 8.5~kB, still 1.0 to 1.3~kB over.
MTC-L carries the leaf key, a 23-hash proof and no CA signature; at 6.6~kB it is the only first-contact ML-DSA-44 flight under 7.2~kB.
It fits only behind the post-quantum ClientHello: after a one-datagram X25519 ClientHello the budget is 3.6~kB and its 5.4~kB flight stalls, and with SecP384r1MLKEM1024, whose server flight is about 0.6~kB larger, the margin shrinks to 64 bytes.
MTC-S adds two ML-DSA-44 cosignatures, 4.8~kB, and overflows with either key: 11.3~kB with ML-DSA-44 and 7.5~kB with ECDSA.
With ECDSA, MTC-L (2.9~kB) is larger than the TAI path (2.4~kB), since the proof outweighs a 64-byte signature.

\begin{table}[t]
\centering
\caption{Which certificate setting and strategy keep one round trip? Median handshake time (ms) on LTE (60~ms RTT, 2\% loss); the small number and shading give the round trips. Hybrid: X25519MLKEM768.}
\label{tab:rtt}
\scriptsize
\setlength{\tabcolsep}{3pt}
\IfFileExists{tables/tab_rtt.tex}{\resizebox{\columnwidth}{!}{\input{tables/tab_rtt.tex}}}{\pending{(no data)}}
\end{table}

\subsection{Round trips per configuration}
On LTE a round trip costs about 61~ms, so the times in Table~\ref{tab:rtt} fall on three levels, about 64, 125 and 187~ms.
With ECDSA and S1 every setting takes one round trip except MTC-S.
With ML-DSA-44 and S1 the full chain, compression, abridging, TAI and MTC-S take two; cached information and MTC-L take one (65.5 and 65.4~ms against 126.4~ms).
5G and MGD repeat the same levels scaled by their RTT (Table~\ref{tab:main}).
With S1 the key-exchange group moves the time by at most 2~ms: on LTE with ECDSA the post-quantum groups take 64.4, 64.6 and 66.1~ms against 64.1~ms for X25519, and SecP384r1MLKEM1024 is the slowest on every network.
On DC, where a round trip costs under a millisecond, every configuration takes 3.2 to 8.1~ms.

\subsection{S1, S2 and S3}
With S2 the first ClientHello carries only the X25519 share, and the HelloRetryRequest adds one round trip: with ECDSA 10.7, 30.7 and 60.7~ms on 5G, MGD and LTE, and 1.1~ms on DC.
The second ClientHello raises the budget to 9.6~kB, so abridging, TAI and MTC-L then fit and S2 takes two round trips, as S1 does with abridging or TAI.
The full chain, compression and MTC-S exceed 9.6~kB and pay for the retry and the stall, 187~ms on LTE.
With ECDSA and MTC-S the retry absorbs the stall and costs only 1.4~ms.
S2 was never faster than S1 by more than 0.1~ms, and under loss it is slower still: on LTE with ECDSA its mean is 146.7~ms against 80.1~ms.
S3 sends the same ClientHello as S1 once the record is known and matched S1 within 0.6~ms in every cell.
Its lookup crossed the full path and took one RTT (0.9, 11.2, 31.0 and 61.1~ms), so a client that resolves per connection pays as much as S2; with a cached record, or a lookup run in parallel with the address query, S3 costs nothing.

\begin{table}[t]
\centering
\caption{What client would each certificate need? Server flight (kB) with the hybrid ClientHello and S1; shading gives the smallest client first flight whose budget holds it: green two 1200-byte datagrams (7.2~kB), yellow two 1472-byte datagrams (8.8~kB), orange three datagrams (10.8~kB), red none. $^*$: computed from measured flights and certificate sizes.}
\label{tab:sens}
\scriptsize
\IfFileExists{tables/tab_sens.tex}{\resizebox{\columnwidth}{!}{\input{tables/tab_sens.tex}}}{\pending{(no data)}}
\end{table}

\subsection{Sensitivity to client and certificate size}
\label{sec:sens}
Because the budget model holds in every cell, Table~\ref{tab:sens} extends the measured flights to configurations we did not run.
A client that sends 1472-byte Initial datagrams, or pads its ClientHello into a third datagram for about 1.2~kB of upstream, lets abridged certificates and TAI fit, so MTC-L is the only fit for the 1200-byte datagrams most stacks send, not for every client.
A two-tier ML-DSA-44 chain, as most servers send, still needs about 12.7~kB, and two ML-DSA SCTs, which an X.509 chain needs for the transparency MTC provides by construction, add 5~kB more.
With an ML-DSA-65 key, MTC-L grows to 8.2~kB and stalls behind 1200-byte datagrams.
A standalone certificate with the CA signature alone would fit with ECDSA, and with ML-DSA-44 only behind larger datagrams.
If a fraction $p$ of clients holds stale landmarks, the expected first-contact time on LTE is $65 + 60\,p$~ms with an ML-DSA-44 key, under 66~ms for the 0.5 to 1.5\% stale clients Chrome's experiment saw \cite{mtc-early}.

\begin{figure}[t]
\centering
\IfFileExists{tables/fig_loss.tex}{\input{tables/fig_loss.tex}}{\pending{(no data)}}
\caption{How loss stretches the handshake on LTE (60~ms RTT, 2\% loss), S1. (a) Distribution of all handshakes for four configurations: MTC-L brings an ML-DSA-44 handshake back to the shape of an ECDSA one. (b) Share of handshakes delayed by more than 50~ms beyond the median against packets per handshake, all 56 S1 cells (circles ECDSA, triangles ML-DSA-44); the dashed fit rises 0.77 points per packet ($r=0.94$).}
\label{fig:loss}
\end{figure}
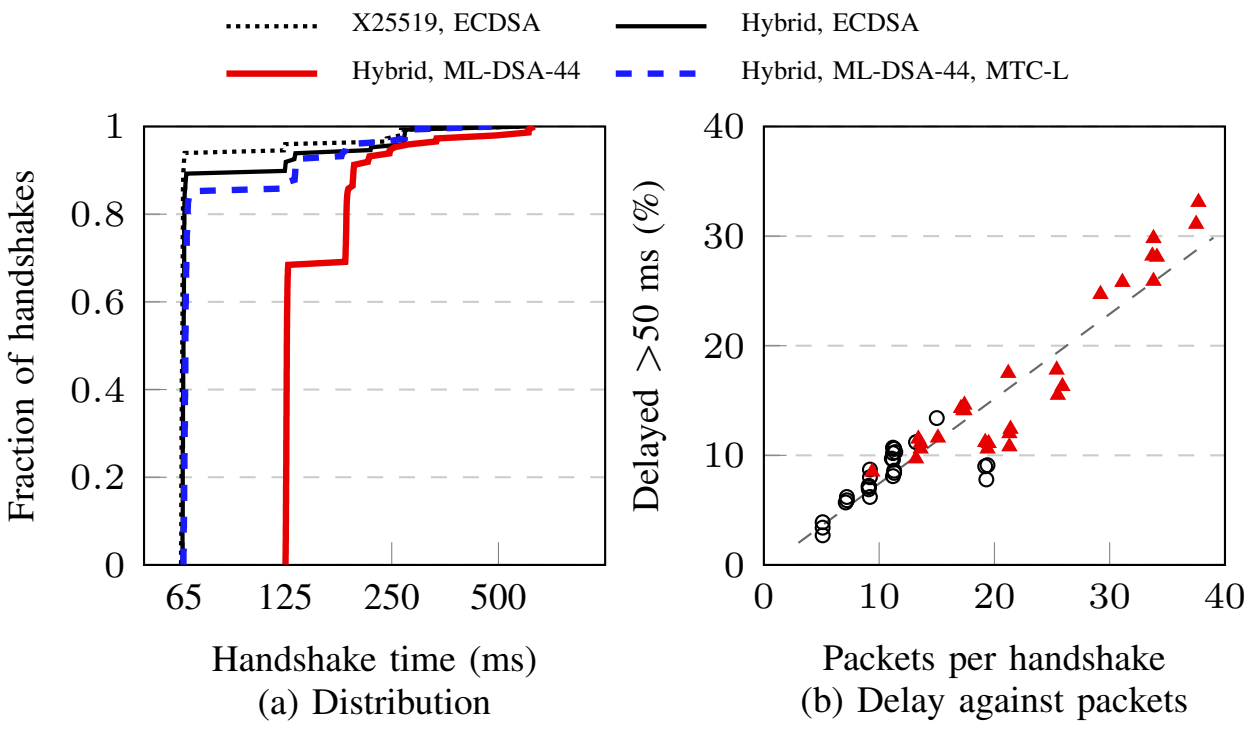

\subsection{Loss and the tail}
On LTE each lost first-flight packet costs about 200~ms, and the tail grows with the packets a handshake carries (Fig.~\ref{fig:loss}).
Across the S1 cells on LTE (Fig.~\ref{fig:loss}b), the share of handshakes delayed by more than 50~ms beyond the median rises by 0.77 percentage points per packet ($r=0.94$), from 5 packets for ECDSA with cached information to 38 for the ML-DSA-44 full chain with SecP384r1MLKEM1024, so each packet a certificate setting removes also shortens the tail.
With ECDSA it is 5.7$\pm$2.1\% (mean$\pm$std over runs) with X25519 and 10.3$\pm$2.6\% with the hybrid, whose second ClientHello datagram is one more packet to lose; with the ML-DSA-44 full chain it is 31.2$\pm$6.1\%, and the 99th percentile reaches 608~ms.
MTC-L brings the mean from 159.6 to 82.6~ms, close to cached information (81.1~ms), and restores the distribution of an ECDSA handshake (Fig.~\ref{fig:loss}a).
On 5G the larger ClientHello helps instead: 1.2\% of X25519 handshakes with ECDSA are delayed by more than 120~ms beyond the median, against 0.1\% with the hybrid, and the 99th percentile falls from 214 to 72~ms; plausibly because the server acknowledges the datagram that arrives, so the client detects the loss of the other one without waiting for the 200~ms timer.

\subsection{CPU cost}
On DC with S1 and the full chain, the client process spends 11.2, 12.3, 12.8 and 15.7~M cycles per connection with ECDSA for X25519, ML-KEM-768, X25519MLKEM768 and SecP384r1MLKEM1024.
ML-DSA-44 adds about 4~M cycles and 1.7 to 1.9~ms, mostly to verify the chain; with MTC-L, whose client checks hashes but no CA signature, the hybrid needs 13.3~M cycles against 17.0~M for the full chain.

\section{Recommendations and limitations}
\emph{Datacenter:} a round trip costs under a millisecond, so computation decides, and every configuration finished within 8.1~ms.
\emph{5G, managed links and LTE:} send the post-quantum share in the first ClientHello (S1, or S3 with a cached record); HelloRetryRequest added a round trip.
With ML-DSA-44, MTC-L keeps first contact at one round trip behind 1200-byte datagrams; abridging or TAI do so only for clients that send larger or more Initial datagrams.
Clients with stale landmarks receive MTC-S and pay one round trip whatever the key.
Returning clients resume their session and need no certificate; cached information helps those without a ticket.
Our results come from one Python stack with its default timers, emulated links, a three-tier X.509 baseline without SCTs and draft -01 Merkle Tree Certificates, which later drafts have revised; the sensitivity rows are computed, not measured.

\section{Conclusion}
On QUIC the key share and the certificate share one budget.
A post-quantum ClientHello doubles that budget, and only a landmark-relative Merkle Tree Certificate fits an ML-DSA-44 first contact into it at 1200-byte datagrams, while the size reductions named in the IETF guidance halve the chain but still cost a round trip.
Sending the post-quantum share at once keeps the handshake at one round trip; HelloRetryRequest adds one, and with large chains a stall on top.

\bibliographystyle{IEEEtran}
\bibliography{references}

\end{document}

%% file: fig_testbed.tex
\begin{tikzpicture}[
  x=1cm, y=1cm, font=\rmfamily\footnotesize,
  >={Stealth[length=5pt,width=4pt]},
  comp/.style={draw=black, line width=0.6pt, fill=white, align=center, inner sep=1pt},
  sub/.style={draw=black!55, line width=0.5pt, fill=white, align=center, inner sep=1pt},
  link/.style={draw=black, line width=1.1pt},
  fan/.style={draw=black!45, dashed, line width=0.5pt},
  sep/.style={draw=black!45, dashed, line width=0.7pt},
  env/.style={font=\rmfamily\small\bfseries, align=left, inner sep=0pt},
  bul/.style={draw=black!55, fill=white, line width=0.5pt, align=left, inner sep=2.5pt,
              font=\rmfamily\footnotesize},
]
\newcommand{\cbox}[5]{\node[comp, minimum width=#3cm, minimum height=#4cm, anchor=south west,
  text width=#3cm-4pt] at (#1,#2) {#5};}
\newcommand{\tbox}[6]{%
  \node[sub, minimum width=#3cm-0.42cm, minimum height=#4cm, anchor=south west,
        text width=#3cm-0.42cm-4pt] at (#1,#2) {#5};
  \node[sub, minimum width=0.42cm, minimum height=#4cm, anchor=south west]
        at (#1+#3-0.42,#2) {};
  \node[rotate=90, font=\rmfamily\scriptsize] at (#1+#3-0.21,#2+#4/2) {#6};}
\newcommand{\stack}[5]{%
  \draw[line width=0.6pt, fill=white] (#1+0.09,#2+0.09) rectangle ++(#3,#4);
  \node[comp, minimum width=#3cm, minimum height=#4cm, anchor=south west,
        font=\rmfamily\small] at (#1,#2) {#5};}

\fill[black!7] (0,0) rectangle (18,9.5);
\draw[sep] (13.3,3.45) -- (13.3,9.5);
\draw[sep] (0,3.45) -- (18,3.45);
\node[env, anchor=north west] at (0.2,9.38) {Emulated Network Environment};
\node[env, anchor=north west] at (13.5,9.38) {Experiment Control};

\cbox{13.55}{7.95}{4.2}{0.62}{Web Dashboard}
\cbox{13.55}{6.95}{4.2}{0.62}{Job Queue}
\cbox{13.55}{5.95}{4.2}{0.62}{Experiment Controller}
\draw[->, link] (15.65,7.95) -- (15.65,7.57);
\draw[->, link] (15.65,6.95) -- (15.65,6.57);
\node[bul, anchor=north west, text width=4.2cm-5pt, minimum height=1.85cm] at (13.55,5.6)
  {- Expand the 672-cell grid\\
   - New container pair per run\\
   - Apply the network profile\\
   - Collect per-run output};

\draw[link] (13.55,6.26) -- (13.15,6.26) -- (13.15,8.88) -- (3.0,8.88);
\draw[->, link] (10.4,8.88) -- (10.4,8.47);
\draw[->, link] (3.0,8.88) -- (3.0,8.47);
\node[font=\rmfamily\scriptsize, fill=black!7, inner sep=1pt] at (6.7,8.88)
  {per-run launch: factors and network profile};

\stack{1.6}{7.75}{2.8}{0.62}{QUIC Server}
\stack{9.0}{7.75}{2.8}{0.62}{QUIC Client}
\node[ellipse, draw=black, dashed, line width=0.7pt, fill=white, minimum width=2.9cm,
      minimum height=0.95cm, align=center, inner sep=0pt, font=\rmfamily\footnotesize]
  (lnk) at (6.7,8.06) {Impaired link\\[-1pt]delay, loss (netem)};
\draw[<->, link] (4.49,8.06) -- (lnk.west);
\draw[<->, link] (lnk.east) -- (9.0,8.06);
\node[font=\rmfamily\scriptsize] at (6.7,7.42) {QUIC handshake over UDP};

\draw[fan] (1.6,7.75) -- (0.4,7.15);  \draw[fan] (4.4,7.75) -- (5.6,7.15);
\draw[fan] (9.0,7.75) -- (7.8,7.15);  \draw[fan] (11.8,7.75) -- (13.0,7.15);
\draw[draw=black!55, fill=black!3, line width=0.6pt] (0.4,3.75) rectangle (5.6,7.15);
\draw[draw=black!55, fill=black!3, line width=0.6pt] (7.8,3.75) rectangle (13.0,7.15);
\node[font=\rmfamily\small] at (3.0,6.88) {Server Container (core 2)};
\node[font=\rmfamily\small] at (10.4,6.88) {Client Container (core 1)};

\tbox{0.6}{5.65}{2.35}{0.95}{PKI\\Generator}{3-tier}
\tbox{3.05}{5.65}{2.35}{0.95}{Certificate\\Optimizer}{opt1--6}
\tbox{0.6}{4.6}{2.35}{0.95}{TLS\\Signer}{ML-DSA}
\tbox{3.05}{4.6}{2.35}{0.95}{DNS\\Resolver}{S3}
\tbox{0.6}{3.92}{4.8}{0.58}{Patched QUIC/TLS stack}{PQC}

\tbox{8.0}{5.65}{2.35}{0.95}{ClientHello\\Builder}{S1--S3}
\tbox{10.45}{5.65}{2.35}{0.95}{Certificate\\State}{cache}
\tbox{8.0}{4.6}{2.35}{0.95}{Handshake\\Timer}{60 s}
\tbox{10.45}{4.6}{2.35}{0.95}{CPU Cycle\\Counter}{perf}
\tbox{8.0}{3.92}{4.8}{0.58}{Patched QUIC/TLS stack}{PQC}

\node[env, rotate=90, align=center] at (0.45,1.65) {Measurement\\ and Analysis};
\cbox{1.0}{1.88}{3.8}{0.68}{Packet Capture}
\cbox{5.25}{1.88}{3.8}{0.68}{Wire-Metric Parser}
\cbox{9.5}{1.88}{3.8}{0.68}{Result Store}
\cbox{13.75}{1.88}{3.8}{0.68}{Analysis and Tables}
\draw[->, link] (4.8,2.22) -- (5.25,2.22);
\draw[->, link] (9.05,2.22) -- (9.5,2.22);
\draw[->, link] (13.3,2.22) -- (13.75,2.22);
\foreach \x/\t in {
  1.0/{- Server interface\\- Every connection\\- No decryption needed},
  5.25/{- Server flight bytes\\- 3$\times$ budget and stalls\\- Handshake bytes only},
  9.5/{- Handshake times\\- CPU cycles\\- Wire metrics per run},
  13.75/{- Medians and 95th pct.\\- Consistency checks\\- Tables and dashboard}}{
  \node[bul, anchor=north west, text width=3.8cm-5pt] at (\x,1.68) {\t};}

\draw[->, link] (2.9,3.75) -- node[right, font=\rmfamily\scriptsize]{capture tap} (2.9,2.56);
\draw[->, link] (11.4,3.75) -- node[right, font=\rmfamily\scriptsize]{timings, counters} (11.4,2.56);
\draw[->, link] (15.65,2.56) -- node[right, font=\rmfamily\scriptsize]{results} (15.65,3.73);
\end{tikzpicture}

%% file: tables/tab_main.tex
\begin{tabular*}{\textwidth}{@{\extracolsep{\fill}}llrrrrrrrr}
\toprule
 & & \multicolumn{2}{c}{X25519} & \multicolumn{2}{c}{ML-KEM-768} & \multicolumn{2}{c}{X25519MLKEM768} & \multicolumn{2}{c}{P384MLKEM1024} \\
\cmidrule(lr){3-4}\cmidrule(lr){5-6}\cmidrule(lr){7-8}\cmidrule(lr){9-10}
Network & Sig. & S1 & S2 & S1 & S2 & S1 & S2 & S1 & S2 \\
\midrule
\multirow{2}{*}{DC} & ECDSA & \cellcolor{green!18}3.7\,{\tiny(1)} & \cellcolor{green!18}3.7\,{\tiny(1)} & \cellcolor{green!18}4.0\,{\tiny(1)} & \cellcolor{orange!30}4.6\,{\tiny(2)} & \cellcolor{green!18}4.3\,{\tiny(1)} & \cellcolor{orange!30}5.4\,{\tiny(2)} & \cellcolor{green!18}5.7\,{\tiny(1)} & \cellcolor{orange!30}6.3\,{\tiny(2)} \\
 & ML-DSA-44 & \cellcolor{orange!30}5.5\,{\tiny(2)} & \cellcolor{orange!30}5.5\,{\tiny(2)} & \cellcolor{orange!30}5.7\,{\tiny(2)} & \cellcolor{red!35}6.3\,{\tiny(3)} & \cellcolor{orange!30}6.1\,{\tiny(2)} & \cellcolor{red!35}6.6\,{\tiny(3)} & \cellcolor{orange!30}7.4\,{\tiny(2)} & \cellcolor{red!35}8.1\,{\tiny(3)} \\
\midrule
\multirow{2}{*}{5G} & ECDSA & \cellcolor{green!18}13.8\,{\tiny(1)} & \cellcolor{green!18}13.8\,{\tiny(1)} & \cellcolor{green!18}14.1\,{\tiny(1)} & \cellcolor{orange!30}24.8\,{\tiny(2)} & \cellcolor{green!18}14.3\,{\tiny(1)} & \cellcolor{orange!30}25.0\,{\tiny(2)} & \cellcolor{green!18}15.8\,{\tiny(1)} & \cellcolor{orange!30}26.5\,{\tiny(2)} \\
 & ML-DSA-44 & \cellcolor{orange!30}25.8\,{\tiny(2)} & \cellcolor{orange!30}25.8\,{\tiny(2)} & \cellcolor{orange!30}25.6\,{\tiny(2)} & \cellcolor{red!35}36.1\,{\tiny(3)} & \cellcolor{orange!30}26.6\,{\tiny(2)} & \cellcolor{red!35}36.5\,{\tiny(3)} & \cellcolor{orange!30}27.3\,{\tiny(2)} & \cellcolor{red!35}37.9\,{\tiny(3)} \\
\midrule
\multirow{2}{*}{MGD} & ECDSA & \cellcolor{green!18}33.9\,{\tiny(1)} & \cellcolor{green!18}33.9\,{\tiny(1)} & \cellcolor{green!18}34.1\,{\tiny(1)} & \cellcolor{orange!30}64.8\,{\tiny(2)} & \cellcolor{green!18}34.4\,{\tiny(1)} & \cellcolor{orange!30}65.1\,{\tiny(2)} & \cellcolor{green!18}35.8\,{\tiny(1)} & \cellcolor{orange!30}66.5\,{\tiny(2)} \\
 & ML-DSA-44 & \cellcolor{orange!30}65.9\,{\tiny(2)} & \cellcolor{orange!30}65.9\,{\tiny(2)} & \cellcolor{orange!30}65.5\,{\tiny(2)} & \cellcolor{red!35}96.1\,{\tiny(3)} & \cellcolor{orange!30}66.0\,{\tiny(2)} & \cellcolor{red!35}96.4\,{\tiny(3)} & \cellcolor{orange!30}67.4\,{\tiny(2)} & \cellcolor{red!35}97.8\,{\tiny(3)} \\
\midrule
\multirow{2}{*}{LTE} & ECDSA & \cellcolor{green!18}64.1\,{\tiny(1)} & \cellcolor{green!18}64.1\,{\tiny(1)} & \cellcolor{green!18}64.4\,{\tiny(1)} & \cellcolor{orange!30}125.1\,{\tiny(2)} & \cellcolor{green!18}64.6\,{\tiny(1)} & \cellcolor{orange!30}125.3\,{\tiny(2)} & \cellcolor{green!18}66.1\,{\tiny(1)} & \cellcolor{orange!30}126.9\,{\tiny(2)} \\
 & ML-DSA-44 & \cellcolor{orange!30}126.2\,{\tiny(2)} & \cellcolor{orange!30}126.3\,{\tiny(2)} & \cellcolor{orange!30}125.9\,{\tiny(2)} & \cellcolor{red!35}186.5\,{\tiny(3)} & \cellcolor{orange!30}126.4\,{\tiny(2)} & \cellcolor{red!35}187.0\,{\tiny(3)} & \cellcolor{orange!30}127.9\,{\tiny(2)} & \cellcolor{red!35}188.4\,{\tiny(3)} \\
\bottomrule
\end{tabular*}

%% file: tables/fig_flight.tex
\begin{tikzpicture}
\begin{groupplot}[group style={group size=2 by 1, horizontal sep=6pt, yticklabels at=edge left},
 scale only axis, width=2.45cm, height=3.0cm, xbar stacked, /pgf/bar width=5pt, xmin=0, xmax=18,
 ymin=-0.6, ymax=6.6, ytick={0,...,6}, yticklabels={{MTC-S},{MTC-L},{TAI},{Abridged},{Compression},{Cached info},{Full chain}},
 xlabel={Server flight (kB)}, xtick={0,3.6,7.2,12}, xticklabels={0,3.6,7.2,12},
 tick label style={font=\scriptsize}, label style={font=\scriptsize}, title style={font=\scriptsize, yshift=-4pt},
 xtick pos=bottom, ytick pos=left, xmajorgrids, grid style={dashed, black!15},
 legend style={font=\scriptsize, draw=none, legend columns=2, column sep=6pt}]
\nextgroupplot[title={ECDSA}, legend to name=flightleg]
\addplot[fill=blue!45, draw=blue!70!black] coordinates {(7.20,0) (2.85,1) (2.45,2) (2.45,3) (2.63,4) (2.45,5) (3.21,6)};
\addplot[fill=red!55, draw=red!70!black] coordinates {(0.32,0) (0.00,1) (0.00,2) (0.00,3) (0.00,4) (0.00,5) (0.00,6)};
\legend{Sent at once (within the budget), Waits one round trip}
\draw[black, thick, densely dashed] (axis cs:7.2,-0.6) -- (axis cs:7.2,6.6);
\draw[black!50, densely dotted] (axis cs:3.6,-0.6) -- (axis cs:3.6,6.6);
\nextgroupplot[title={ML-DSA-44}]
\addplot[fill=blue!45, draw=blue!70!black] coordinates {(7.20,0) (6.59,1) (7.20,2) (7.20,3) (7.20,4) (4.13,5) (7.20,6)};
\addplot[fill=red!55, draw=red!70!black] coordinates {(4.05,0) (0.00,1) (1.25,2) (0.98,3) (9.03,4) (0.00,5) (9.77,6)};
\draw[black, thick, densely dashed] (axis cs:7.2,-0.6) -- (axis cs:7.2,6.6);
\draw[black!50, densely dotted] (axis cs:3.6,-0.6) -- (axis cs:3.6,6.6);
\end{groupplot}
\node[anchor=south] at ($(group c1r1.north east)!0.5!(group c2r1.north west)+(0,12pt)$) {\ref{flightleg}};
\end{tikzpicture}

%% file: tables/tab_rtt.tex
\begin{tabular}{@{}lrrrrrr@{}}
\toprule
 & \multicolumn{2}{c}{X25519, S1} & \multicolumn{2}{c}{Hybrid, S1} & \multicolumn{2}{c}{Hybrid, S2} \\
\cmidrule(lr){2-3}\cmidrule(lr){4-5}\cmidrule(lr){6-7}
Setting & ECDSA & ML-DSA & ECDSA & ML-DSA & ECDSA & ML-DSA \\
\midrule
Full chain & \cellcolor{green!18}64\,{\tiny(1)} & \cellcolor{orange!30}126\,{\tiny(2)} & \cellcolor{green!18}65\,{\tiny(1)} & \cellcolor{orange!30}126\,{\tiny(2)} & \cellcolor{orange!30}125\,{\tiny(2)} & \cellcolor{red!35}187\,{\tiny(3)} \\
Cached info & \cellcolor{green!18}64\,{\tiny(1)} & \cellcolor{green!18}65\,{\tiny(1)} & \cellcolor{green!18}64\,{\tiny(1)} & \cellcolor{green!18}65\,{\tiny(1)} & \cellcolor{orange!30}125\,{\tiny(2)} & \cellcolor{orange!30}126\,{\tiny(2)} \\
Compression & \cellcolor{green!18}64\,{\tiny(1)} & \cellcolor{orange!30}126\,{\tiny(2)} & \cellcolor{green!18}65\,{\tiny(1)} & \cellcolor{orange!30}126\,{\tiny(2)} & \cellcolor{orange!30}125\,{\tiny(2)} & \cellcolor{red!35}187\,{\tiny(3)} \\
Abridged & \cellcolor{green!18}64\,{\tiny(1)} & \cellcolor{orange!30}125\,{\tiny(2)} & \cellcolor{green!18}64\,{\tiny(1)} & \cellcolor{orange!30}125\,{\tiny(2)} & \cellcolor{orange!30}125\,{\tiny(2)} & \cellcolor{orange!30}127\,{\tiny(2)} \\
TAI & \cellcolor{green!18}64\,{\tiny(1)} & \cellcolor{orange!30}125\,{\tiny(2)} & \cellcolor{green!18}64\,{\tiny(1)} & \cellcolor{orange!30}125\,{\tiny(2)} & \cellcolor{orange!30}125\,{\tiny(2)} & \cellcolor{orange!30}126\,{\tiny(2)} \\
MTC-L & \cellcolor{green!18}64\,{\tiny(1)} & \cellcolor{orange!30}125\,{\tiny(2)} & \cellcolor{green!18}64\,{\tiny(1)} & \cellcolor{green!18}65\,{\tiny(1)} & \cellcolor{orange!30}125\,{\tiny(2)} & \cellcolor{orange!30}126\,{\tiny(2)} \\
MTC-S & \cellcolor{orange!30}125\,{\tiny(2)} & \cellcolor{orange!30}126\,{\tiny(2)} & \cellcolor{orange!30}125\,{\tiny(2)} & \cellcolor{orange!30}126\,{\tiny(2)} & \cellcolor{orange!30}126\,{\tiny(2)} & \cellcolor{red!35}186\,{\tiny(3)} \\
\bottomrule
\end{tabular}

%% file: tables/tab_sens.tex
\begin{tabular}{@{}lrrr@{}}
\toprule
Certificate & ECDSA & ML-DSA-44 & ML-DSA-65$^*$ \\
\midrule
Full chain, 3 tiers & \cellcolor{green!18}3.2 & \cellcolor{red!35}17.0 & \cellcolor{red!35}22.7 \\
Full chain, 2 tiers$^*$ & \cellcolor{green!18}2.7 & \cellcolor{red!35}12.7 & \cellcolor{red!35}16.8 \\
3 tiers + 2 SCTs$^*$ & \cellcolor{green!18}3.5 & \cellcolor{red!35}22.1 & \cellcolor{red!35}27.9 \\
Abridged & \cellcolor{green!18}2.4 & \cellcolor{yellow!35}8.2 & \cellcolor{orange!30}10.7 \\
TAI & \cellcolor{green!18}2.4 & \cellcolor{yellow!35}8.5 & \cellcolor{red!35}11.0 \\
MTC-L & \cellcolor{green!18}2.9 & \cellcolor{green!18}6.6 & \cellcolor{yellow!35}8.2 \\
MTC-S, CA + mirror & \cellcolor{yellow!35}7.5 & \cellcolor{red!35}11.3 & \cellcolor{red!35}12.9 \\
MTC-S, CA only$^*$ & \cellcolor{green!18}5.0 & \cellcolor{yellow!35}8.7 & \cellcolor{orange!30}10.3 \\
\bottomrule
\end{tabular}

%% file: tables/fig_loss.tex
\begin{tikzpicture}
\begin{axis}[scale only axis, width=3.05cm, height=2.9cm, ytick pos=left, xtick pos=bottom, ymajorgrids, grid style={dashed, black!20}, tick label style={font=\scriptsize}, label style={font=\scriptsize}, xlabel style={align=center}, name=a, xmode=log, xmin=50, xmax=1000, ymin=0, ymax=1,
 xtick={65,125,250,500}, xticklabels={65,125,250,500}, ylabel={Fraction of handshakes},
 xlabel={Handshake time (ms)\\(a) Distribution}, legend columns=2,
 legend style={font=\tiny, draw=none, fill=none, at={(1.1,1.04)}, anchor=south, column sep=4pt, cells={anchor=west}}]
\addplot[black, densely dotted, thick] coordinates {(63.6,0.0012) (63.6,0.0071) (63.6,0.0142) (63.6,0.0201) (63.6,0.0272) (63.6,0.0343) (63.6,0.0402) (63.6,0.0473) (63.7,0.0544) (63.7,0.0604) (63.7,0.0675) (63.7,0.0746) (63.7,0.0805) (63.7,0.0876) (63.7,0.0947) (63.7,0.1006) (63.7,0.1077) (63.7,0.1148) (63.7,0.1207) (63.7,0.1278) (63.7,0.1349) (63.7,0.1408) (63.7,0.1479) (63.7,0.1550) (63.7,0.1609) (63.7,0.1680) (63.7,0.1751) (63.7,0.1811) (63.8,0.1882) (63.8,0.1953) (63.8,0.2012) (63.8,0.2083) (63.8,0.2154) (63.8,0.2213) (63.8,0.2284) (63.8,0.2355) (63.8,0.2414) (63.8,0.2485) (63.8,0.2556) (63.8,0.2615) (63.8,0.2686) (63.8,0.2757) (63.8,0.2817) (63.8,0.2888) (63.8,0.2959) (63.8,0.3018) (63.8,0.3089) (63.8,0.3160) (63.8,0.3219) (63.9,0.3290) (63.9,0.3361) (63.9,0.3420) (63.9,0.3491) (63.9,0.3562) (63.9,0.3621) (63.9,0.3692) (63.9,0.3763) (63.9,0.3822) (63.9,0.3893) (63.9,0.3964) (63.9,0.4024) (63.9,0.4095) (63.9,0.4166) (63.9,0.4225) (64.0,0.4296) (64.0,0.4367) (64.0,0.4426) (64.0,0.4497) (64.0,0.4568) (64.0,0.4627) (64.0,0.4698) (64.0,0.4769) (64.1,0.4828) (64.1,0.4899) (64.1,0.4970) (64.1,0.5030) (64.1,0.5101) (64.1,0.5172) (64.1,0.5231) (64.1,0.5302) (64.1,0.5373) (64.1,0.5432) (64.2,0.5503) (64.2,0.5574) (64.2,0.5633) (64.2,0.5704) (64.2,0.5775) (64.2,0.5834) (64.2,0.5905) (64.2,0.5976) (64.2,0.6036) (64.2,0.6107) (64.2,0.6178) (64.2,0.6237) (64.2,0.6308) (64.2,0.6379) (64.2,0.6438) (64.2,0.6509) (64.3,0.6580) (64.3,0.6639) (64.3,0.6710) (64.3,0.6781) (64.3,0.6840) (64.3,0.6911) (64.3,0.6982) (64.3,0.7041) (64.3,0.7112) (64.3,0.7183) (64.3,0.7243) (64.3,0.7314) (64.3,0.7385) (64.3,0.7444) (64.3,0.7515) (64.3,0.7586) (64.3,0.7645) (64.4,0.7716) (64.4,0.7787) (64.4,0.7846) (64.4,0.7917) (64.4,0.7988) (64.4,0.8047) (64.4,0.8118) (64.4,0.8189) (64.4,0.8249) (64.4,0.8320) (64.4,0.8391) (64.4,0.8450) (64.4,0.8521) (64.4,0.8592) (64.5,0.8651) (64.5,0.8722) (64.5,0.8793) (64.5,0.8852) (64.5,0.8923) (64.6,0.8994) (64.7,0.9053) (64.8,0.9124) (64.8,0.9195) (64.9,0.9254) (64.9,0.9325) (65.1,0.9396) (124.1,0.9456) (124.6,0.9527) (125.1,0.9598) (241.5,0.9657) (241.9,0.9728) (264.3,0.9799) (264.6,0.9858) (265.5,0.9929) (598.5,1.0000)}; \addlegendentry{X25519, ECDSA}
\addplot[black, thick] coordinates {(64.1,0.0010) (64.1,0.0072) (64.2,0.0134) (64.2,0.0207) (64.2,0.0269) (64.2,0.0341) (64.2,0.0403) (64.2,0.0476) (64.2,0.0538) (64.2,0.0610) (64.2,0.0672) (64.2,0.0745) (64.2,0.0807) (64.2,0.0879) (64.3,0.0941) (64.3,0.1013) (64.3,0.1075) (64.3,0.1148) (64.3,0.1210) (64.3,0.1282) (64.3,0.1344) (64.3,0.1417) (64.3,0.1479) (64.3,0.1551) (64.3,0.1613) (64.3,0.1686) (64.3,0.1748) (64.3,0.1820) (64.3,0.1882) (64.3,0.1954) (64.3,0.2017) (64.3,0.2079) (64.3,0.2151) (64.3,0.2213) (64.3,0.2285) (64.3,0.2347) (64.3,0.2420) (64.3,0.2482) (64.3,0.2554) (64.3,0.2616) (64.4,0.2689) (64.4,0.2751) (64.4,0.2823) (64.4,0.2885) (64.4,0.2958) (64.4,0.3020) (64.4,0.3092) (64.4,0.3154) (64.4,0.3226) (64.4,0.3289) (64.4,0.3361) (64.4,0.3423) (64.4,0.3495) (64.4,0.3557) (64.4,0.3630) (64.4,0.3692) (64.4,0.3764) (64.4,0.3826) (64.5,0.3899) (64.5,0.3961) (64.5,0.4023) (64.5,0.4095) (64.5,0.4157) (64.5,0.4230) (64.5,0.4292) (64.5,0.4364) (64.5,0.4426) (64.5,0.4498) (64.5,0.4560) (64.5,0.4633) (64.6,0.4695) (64.6,0.4767) (64.6,0.4829) (64.6,0.4902) (64.6,0.4964) (64.6,0.5036) (64.7,0.5098) (64.7,0.5171) (64.7,0.5233) (64.7,0.5305) (64.7,0.5367) (64.7,0.5440) (64.7,0.5502) (64.7,0.5574) (64.7,0.5636) (64.7,0.5708) (64.8,0.5770) (64.8,0.5843) (64.8,0.5905) (64.8,0.5977) (64.8,0.6039) (64.8,0.6101) (64.8,0.6174) (64.8,0.6236) (64.8,0.6308) (64.8,0.6370) (64.8,0.6443) (64.8,0.6505) (64.9,0.6577) (64.9,0.6639) (64.9,0.6711) (64.9,0.6774) (64.9,0.6846) (64.9,0.6908) (64.9,0.6980) (64.9,0.7042) (64.9,0.7115) (64.9,0.7177) (64.9,0.7249) (64.9,0.7311) (64.9,0.7384) (64.9,0.7446) (64.9,0.7518) (64.9,0.7580) (64.9,0.7653) (64.9,0.7715) (65.0,0.7787) (65.0,0.7849) (65.0,0.7921) (65.0,0.7983) (65.0,0.8046) (65.0,0.8118) (65.0,0.8180) (65.0,0.8252) (65.1,0.8314) (65.1,0.8387) (65.1,0.8449) (65.2,0.8521) (65.4,0.8583) (65.4,0.8656) (65.5,0.8718) (65.6,0.8790) (65.7,0.8852) (65.8,0.8925) (124.8,0.8987) (125.1,0.9059) (125.3,0.9121) (125.6,0.9193) (132.8,0.9255) (133.3,0.9328) (133.7,0.9390) (217.8,0.9462) (218.4,0.9524) (270.8,0.9597) (271.0,0.9659) (271.3,0.9731) (271.6,0.9793) (272.5,0.9866) (272.9,0.9928) (598.1,1.0000)}; \addlegendentry{Hybrid, ECDSA}
\addplot[red!90!black, very thick] coordinates {(125.3,0.0011) (125.4,0.0068) (125.4,0.0136) (125.4,0.0204) (125.5,0.0272) (125.5,0.0341) (125.5,0.0409) (125.5,0.0477) (125.6,0.0545) (125.6,0.0613) (125.6,0.0681) (125.6,0.0738) (125.6,0.0806) (125.6,0.0874) (125.7,0.0942) (125.7,0.1010) (125.7,0.1078) (125.7,0.1146) (125.7,0.1215) (125.7,0.1283) (125.7,0.1351) (125.8,0.1419) (125.8,0.1476) (125.8,0.1544) (125.8,0.1612) (125.8,0.1680) (125.8,0.1748) (125.8,0.1816) (125.9,0.1884) (125.9,0.1952) (125.9,0.2020) (125.9,0.2089) (125.9,0.2145) (125.9,0.2213) (126.0,0.2281) (126.0,0.2350) (126.0,0.2418) (126.0,0.2486) (126.0,0.2554) (126.0,0.2622) (126.0,0.2690) (126.0,0.2758) (126.0,0.2826) (126.1,0.2883) (126.1,0.2951) (126.1,0.3019) (126.1,0.3087) (126.1,0.3156) (126.1,0.3224) (126.1,0.3292) (126.1,0.3360) (126.2,0.3428) (126.2,0.3496) (126.2,0.3564) (126.2,0.3621) (126.2,0.3689) (126.2,0.3757) (126.2,0.3825) (126.2,0.3893) (126.3,0.3961) (126.3,0.4030) (126.3,0.4098) (126.3,0.4166) (126.3,0.4234) (126.3,0.4291) (126.3,0.4359) (126.3,0.4427) (126.4,0.4495) (126.4,0.4563) (126.4,0.4631) (126.4,0.4699) (126.4,0.4767) (126.4,0.4835) (126.4,0.4904) (126.4,0.4972) (126.4,0.5028) (126.5,0.5096) (126.5,0.5165) (126.5,0.5233) (126.5,0.5301) (126.5,0.5369) (126.6,0.5437) (126.6,0.5505) (126.6,0.5573) (126.6,0.5641) (126.6,0.5709) (126.7,0.5766) (126.7,0.5834) (126.8,0.5902) (126.8,0.5970) (126.8,0.6039) (126.8,0.6107) (126.9,0.6175) (126.9,0.6243) (126.9,0.6311) (127.0,0.6379) (127.0,0.6436) (127.1,0.6504) (127.1,0.6572) (127.3,0.6640) (127.3,0.6708) (127.4,0.6776) (127.6,0.6844) (184.8,0.6913) (185.0,0.6981) (185.2,0.7049) (185.2,0.7117) (185.3,0.7174) (185.4,0.7242) (185.6,0.7310) (185.6,0.7378) (185.7,0.7446) (185.8,0.7514) (185.9,0.7582) (186.0,0.7650) (186.0,0.7719) (186.1,0.7787) (186.1,0.7855) (186.2,0.7911) (186.2,0.7980) (186.3,0.8048) (186.4,0.8116) (186.5,0.8184) (186.6,0.8252) (186.8,0.8320) (187.0,0.8388) (187.3,0.8456) (187.8,0.8524) (188.6,0.8581) (193.9,0.8649) (194.0,0.8717) (194.3,0.8785) (194.6,0.8854) (194.8,0.8922) (195.0,0.8990) (195.4,0.9058) (195.8,0.9126) (214.1,0.9194) (215.2,0.9262) (216.3,0.9319) (246.3,0.9387) (246.7,0.9455) (253.5,0.9523) (278.4,0.9591) (333.7,0.9659) (334.6,0.9728) (491.6,0.9796) (607.8,0.9864) (608.2,0.9932) (631.5,1.0000)}; \addlegendentry{Hybrid, ML-DSA-44}
\addplot[blue!90, very thick, dashed] coordinates {(64.5,0.0010) (64.6,0.0073) (64.6,0.0135) (64.6,0.0208) (64.6,0.0270) (64.7,0.0343) (64.7,0.0405) (64.7,0.0478) (64.7,0.0541) (64.7,0.0613) (64.7,0.0676) (64.7,0.0738) (64.7,0.0811) (64.8,0.0873) (64.8,0.0946) (64.8,0.1008) (64.8,0.1081) (64.8,0.1143) (64.8,0.1216) (64.8,0.1279) (64.8,0.1341) (64.8,0.1414) (64.9,0.1476) (64.9,0.1549) (64.9,0.1611) (64.9,0.1684) (64.9,0.1746) (64.9,0.1819) (64.9,0.1881) (64.9,0.1954) (65.0,0.2017) (65.0,0.2079) (65.0,0.2152) (65.0,0.2214) (65.0,0.2287) (65.0,0.2349) (65.0,0.2422) (65.0,0.2484) (65.1,0.2557) (65.1,0.2620) (65.1,0.2682) (65.1,0.2755) (65.1,0.2817) (65.1,0.2890) (65.1,0.2952) (65.1,0.3025) (65.1,0.3087) (65.2,0.3160) (65.2,0.3222) (65.2,0.3295) (65.2,0.3358) (65.2,0.3420) (65.2,0.3493) (65.2,0.3555) (65.2,0.3628) (65.2,0.3690) (65.2,0.3763) (65.3,0.3825) (65.3,0.3898) (65.3,0.3960) (65.3,0.4023) (65.3,0.4096) (65.3,0.4158) (65.3,0.4231) (65.3,0.4293) (65.3,0.4366) (65.4,0.4428) (65.4,0.4501) (65.4,0.4563) (65.4,0.4636) (65.4,0.4699) (65.4,0.4761) (65.4,0.4834) (65.4,0.4896) (65.4,0.4969) (65.4,0.5031) (65.4,0.5104) (65.4,0.5166) (65.4,0.5239) (65.5,0.5301) (65.5,0.5364) (65.5,0.5437) (65.5,0.5499) (65.5,0.5572) (65.5,0.5634) (65.5,0.5707) (65.5,0.5769) (65.5,0.5842) (65.5,0.5904) (65.6,0.5977) (65.6,0.6040) (65.6,0.6102) (65.6,0.6175) (65.6,0.6237) (65.6,0.6310) (65.6,0.6372) (65.7,0.6445) (65.7,0.6507) (65.7,0.6580) (65.7,0.6642) (65.7,0.6705) (65.8,0.6778) (65.8,0.6840) (65.8,0.6913) (65.9,0.6975) (65.9,0.7048) (65.9,0.7110) (65.9,0.7183) (66.0,0.7245) (66.0,0.7318) (66.0,0.7380) (66.0,0.7443) (66.0,0.7516) (66.1,0.7578) (66.2,0.7651) (66.2,0.7713) (66.2,0.7786) (66.3,0.7848) (66.3,0.7921) (66.4,0.7983) (66.4,0.8046) (66.4,0.8119) (66.5,0.8181) (66.5,0.8254) (66.7,0.8316) (66.9,0.8389) (67.3,0.8451) (68.0,0.8524) (125.1,0.8586) (125.5,0.8659) (125.7,0.8721) (133.0,0.8784) (133.2,0.8857) (133.4,0.8919) (133.6,0.8992) (133.7,0.9054) (134.0,0.9127) (134.2,0.9189) (135.2,0.9262) (180.3,0.9324) (181.2,0.9387) (185.4,0.9459) (186.1,0.9522) (187.2,0.9595) (243.0,0.9657) (272.0,0.9730) (272.4,0.9792) (272.9,0.9865) (274.3,0.9927) (479.7,1.0000)}; \addlegendentry{Hybrid, ML-DSA-44, MTC-L}
\end{axis}
\begin{axis}[scale only axis, width=3.05cm, height=2.9cm, ytick pos=left, xtick pos=bottom, ymajorgrids, grid style={dashed, black!20}, tick label style={font=\scriptsize}, label style={font=\scriptsize}, xlabel style={align=center}, at={(a.east)}, anchor=west, xshift=1.05cm, xmin=0, xmax=40, ymin=0, ymax=40,
 ylabel={Delayed $>$50 ms (\%)}, xlabel={Packets per handshake\\(b) Delay against packets}]
\addplot[only marks, mark=o, black, mark size=1.3pt] coordinates {(7.1,5.7) (5.1,3.4) (7.2,5.9) (5.1,2.7) (5.1,3.9) (7.2,6.2) (15.0,13.4) (11.1,9.7) (9.1,7.1) (11.2,9.6) (9.1,6.9) (9.1,7.2) (11.3,8.4) (19.2,9.0) (11.4,10.3) (9.2,8.7) (11.2,10.2) (9.2,6.2) (9.1,7.2) (11.3,8.6) (19.3,7.8) (13.2,11.2) (9.2,8.0) (11.3,10.6) (11.2,8.1) (11.2,10.7) (11.3,10.6) (19.4,9.1)};
\addplot[only marks, mark=triangle*, red!90!black, mark size=1.4pt] coordinates {(31.1,25.8) (9.4,8.5) (29.2,24.7) (15.1,11.6) (17.1,14.3) (13.2,9.7) (21.2,17.5) (34.1,28.1) (13.4,11.5) (33.8,25.9) (19.4,10.6) (19.2,11.2) (17.3,14.1) (25.4,17.8) (37.5,31.1) (13.6,10.6) (33.7,28.2) (19.5,11.1) (21.3,12.0) (17.4,14.6) (25.5,15.5) (37.7,33.1) (13.6,11.1) (33.8,29.8) (21.4,12.4) (21.3,10.8) (17.4,14.1) (25.9,16.3)};
\addplot[black!60, dashed, domain=3:39] {-0.307+0.7734*x};
\end{axis}
\end{tikzpicture}